# Enhanced superconductivity at $KTaO_3$ interfaces with manganite buffer layers

Zhengshuai Yang[1,†], Ming Qin[1,†], Chunwen Wang[2,†], Zhanqi Zhou[3], Yishuai Wang[1], He Tian[3], Meng Zhang[1,*], Wu Zhou[2,*] and Yanwu Xie[1,4,*]

[1]School of Physics, Zhejiang University, Hangzhou 310027, China
[2]School of Physical Sciences, University of Chinese Academy of Sciences, Beijing 100049, China
[3]Center of Electron Microscopy, State Key Laboratory of Silicon Materials, School of Materials Science and Engineering, Zhejiang University, Hangzhou 310027, China
[4]Hefei National Laboratory, Hefei 230088, China

[†]These authors contributed equally: Zhengshuai Yang, Ming Qin, Chunwen Wang

[*]e-mail: physmzhang@zju.edu.cn; wuzhou@ucas.ac.cn; ywxie@zju.edu.cn

## Abstract

**Interfacial superconductivity in $KTaO_3$ offers a superior platform for exploring two-dimensional quantum states, yet deterministic $T_c$ enhancement remains challenging. Here, we demonstrate $T_c$ enhancement across all principal $KTaO_3$ orientations by incorporating a manganite buffer layer. We achieve a record midpoint $T_c$ of 3.85 K on (111), triple $T_c$ to 3.0 K on (110), and induce superconductivity at the previously inactive (001) interface. Intriguingly, this enhancement is decoupled from the sheet carrier density, which remains nearly constant. Our comparative experiments suggest that this enhancement is associated with an extrinsic electric double layer formed above the $KTaO_3$ channel. Our results indicate that the buffer acts as a tunable charge sink with a Mn-valence-governed scavenging capacity. The resulting charge accumulation can induce a reciprocal screening charge that deepens and sharpens the $KTaO_3$ potential well. Consistent with enhanced spatial confinement, the effective superconducting thickness is reduced to < 2 nm for the (111) and (110) orientations–reaching ~1.3 nm in $SrMnO_3$-buffered (111) interfaces. The enhanced transition temperatures push oxide interface superconductivity into the liquid-helium-4 window.**

# Introduction

Two-dimensional (2D) superconductivity at oxide heterointerfaces[1–7] provides a fertile ground for exploring emergent quantum phases driven by the coupling of spin, charge, and orbital degrees of freedom[8]. Since the discovery of a quasi-2D electron gas (q-2DEG)[1] and superconductivity[2] at the $LaAlO_3/SrTiO_3$ (LAO/STO) interface, persistent efforts have sought to elevate its superconducting transition temperature ($T_c$), which typically resides at 0.20~0.35 K[2,3,9]. While strategic engineering of STO-based systems—such as ferroelectric substitution[10–12] or epitaxial strain in thin films[13,14]—has successfully pushed $T_c$ to ~0.67 K, these values remain well below the liquid-helium temperature regime. Recently, $KTaO_3$ (KTO) based interfaces[4–6,15] have emerged as a distinct class of oxide superconductors, hosting 2D collective states with $T_c$ values that transcend the STO limits by several-fold. This advancement, rooted in the strong spin-orbit coupling of the Ta $5d$ orbitals[16–22], has shifted oxide interface superconductivity research into a new temperature window, positioning KTO as a premier arena for exploring the 2D superconducting limit.

A defining characteristic of KTO superconductivity is its pronounced crystallographic orientation dependence[4,5,15]. While (111) and (110) interfaces exhibit robust superconductivity ($T_c \approx 2$ K and 1 K, respectively)[4,5], the (001) orientation remains notably challenging to induce. Early electric-double-layer transistor (EDLT) studies[15] reported $T_c \approx 50$ mK on (001) surfaces, and while recent reports[23] on $CaZrO_3$/KTO(001) reached ~250 mK, the (001) interface remains non-superconducting in most heterostructures[4,5,24]—a disparity that remains a subject of active debate. Recent strategies to boost $T_c$ have invoked ferroelectric proximity effects and quantum fluctuations[25], pushing $T_c$ to 2.9 K at the LAO/$KTa_{0.992}Nb_{0.008}O_3$ (111) interface. However, technical constraints have precluded comparable enhancements across other principal orientations. Inspired by modulation doping in semiconductors[26], an alternative strategy involves interface engineering via buffer layer insertion. While thin buffers have dramatically enhanced mobility in STO systems[27], their potential for advancing interfacial superconductivity remains largely unexplored. Recent theoretical calculations[28] also suggest that the electronic confinement can influence the orientation dependence of $T_c$ in KTO.

Here, we demonstrate a universal and striking enhancement of $T_c$ across all three principal KTO orientations by incorporating a strategic manganite buffer layer in LAO/KTO heterostructures. Our approach yields a record-high midpoint $T_c$ of 3.85 K for the (111) interface and a threefold increase to 3.0 K for (110), while inducing robust superconductivity in the previously inactive (001) interface. Intriguingly, this $T_c$ boosting is strikingly decoupled from the sheet carrier density ($n_s$), which remains nearly constant across the buffer-composition series. Instead, our findings point toward an electrostatic reconfiguration of the interfacial potential well. The manganite buffer scavenges electrons from the LAO overlayer, which can induce a reciprocal positive screening charge at the KTO surface. This positive background can deepen and sharpen the potential well. For (111) and (110) orientations, the effective superconducting thickness decreases from ~4–8 nm down to < 2 nm, consistent with enhanced spatial confinement. In contrast, the emergent (001) superconductivity persists within a more diffuse channel (~30 nm). Our results demonstrate an effective route to enhancing superconductivity at KTO interfaces through manganite buffering.

# Results

## Structural characterization of manganite-buffered KTO interfaces

To investigate the impact of interfacial buffering, we synthesized LAO/$La_{1-x}Sr_xMnO_3$/KTO heterostructures (hereafter LAO/$LS_xMO$/KTO; x = 1 in Fig. 1a; see **Methods**) across the three principal crystallographic orientations: (001), (110), and (111). Atomic-resolution scanning transmission electron microscopy (STEM) confirms the coherent epitaxial growth of the $LS_xMO$ buffer on KTO substrates across all orientations (Fig. 1b, Supplementary Fig. 1). While the $LS_xMO$ buffer is crystalline, the top LAO capping layer remains amorphous, consistent with standard LAO/KTO heterostructures[4,5,29].

Electron energy-loss spectroscopy (EELS) mapping reveals a distinctly asymmetric interfacial diffusion profile (Fig. 1c, Supplementary Figs. 2-3): while Mn cations exhibit a subtle upward migration into the LAO capping layer, no Mn diffusion into KTO is detected. Conversely, a noticeable upward diffusion of Ta into the buffer layer is observed across all three orientations (Fig. 1c, Supplementary Fig. 2) and the investigated Sr content $x$ (Fig. 1c, Supplementary Fig. 3), consistent with previous reports at KTO interfaces[18,30]. Although the buffer layers exhibit some microstructural variations, no clear systematic evolution with Sr content is apparent in the EELS maps (Fig. 1c, Supplementary Fig. 3).

## Universal enhancement of $T_c$ across KTO orientations via SMO buffering

The impact of the manganite buffer on the superconducting ground state is immediate and profound. Among the various buffer compositions investigated in the $LS_xMO$ series, the $SrMnO_3$ (SMO) endmember—corresponding to the nominal $Mn^{4+}$ state—consistently yielded the highest transition temperatures. We therefore focus on SMO-buffered interfaces to establish the performance benchmarks.

Figure 2 presents the temperature-dependent sheet resistance ($R_s$) for both unbuffered and SMO-buffered interfaces. In the standard LAO/KTO, $T_c$ (defined at 50% of the normal-state resistance, $R_n$) exhibits the characteristic orientation dependence: $T_c \approx 1.8$ K for (111) and ~0.8 K for (110), while the (001) interface remains non-superconducting down to our measurement limit (Fig. 2a). Upon the insertion of a 2-nm SMO buffer, we observe a universal and striking enhancement of $T_c$ across all orientations (Fig. 2b, Supplementary Fig. 4). Notably, the (111) interface achieves a record-high $T_c$ of 3.85 K, with the superconducting onset (90% $R_n$) reaching 6.1 K (Supplementary Fig. 4a). Simultaneously, the (110) orientation exhibits a threefold leap to 3.0 K, a value that significantly exceeds even the best unbuffered (111) samples. Additionally, the previously inactive (001) interface transitions into a superconducting state with an emergent $T_c \approx 178$ mK.

To contextualize these results, Fig. 2c compares our findings with reported $T_c$ values[4–6,15–17,23–25,30–38]. Our SMO-buffered (111) and (110) interfaces exhibit the highest $T_c$ values reported to date for their respective KTO orientations. This shift toward the liquid-helium-4 temperature window—achieved here without external gating—demonstrates the effectiveness of manganite buffering in enhancing KTO interfacial superconductivity.

## Mn-valence-driven modulation and charge transfer

To identify the physical parameter driving the $T_c$ enhancement, we systematically tuned the electronic state of the buffer. We first optimized the thickness, finding that $T_c$ follows a dome-shaped dependence on SMO thickness, peaking at ~2-3 nm corresponding to the coherent epitaxial limit of the cubic phase (Fig. 3a, Supplementary Fig. 5). Maintaining a 2-nm buffer to ensure crystalline quality, we explored the impact of the Mn valence state through Sr-substitution (x) in $LS_xMO$ and stoichiometric control via growth oxygen pressure, $p(O_2)$, in $SrMnO_{3-\delta}$. To ensure rigorous comparison, each series was synthesized under identical parameters—varying only the intended control variable.

Remarkably, $T_c$ exhibits a near-linear scaling with x across both (111) and (110) orientations (Fig. 3b). For (111), $T_c$ rises monotonically from ~2.3 K for $LaMnO_3$ (x = 0) to 3.3 K for SMO (x = 1), while (110) shows a parallel enhancement from ~2.0 K to ~2.8 K. A consistent trend is observed in the $p(O_2)$ series (Fig. 3c), where $T_c$ increases with oxygen pressure. Control experiments using inert gases ($N_2$ or Ar) yielded no such enhancement, indicating that the $T_c$ enhancement is associated with oxygen stoichiometry and the related Mn valence changes, rather than total growth pressure.

In standard LAO/KTO, the LAO overlayer serves as an electron reservoir that populates the interfacial potential well[39]. We find that while this reservoir function remains intact, the $LS_xMO$ layer introduces a competing epitaxial charge sink. The role of the LAO overlayer is supported by control experiments showing that SMO/KTO bilayers (lacking the LAO cap) remain insulating, identifying the LAO as the requisite electron source. EELS white-line analysis[40–42] (Fig. 3d, Supplementary Fig. 6) reveals that the measured Mn valence in the buffered manganite is significantly lower than their nominal values, providing spectroscopic evidence for substantial electron transfer from the LAO reservoir into the buffer.

## Decoupling of $T_c$ from carrier density and evidence for enhanced spatial confinement

To investigate the origin of the observed $T_c$ enhancement, we performed detailed transport measurements on the systematic $LS_xMO$ series. Conventionally, superconducting modulation at oxide interfaces is associated with an accumulation of $n_s$[3]. While recent studies on KTO interfaces have reported $T_c$ scaling with $n_s$[24], prior studies suggested that the spatial distribution of carriers also plays an important role in KTO superconductivity[6,16,24]. Strikingly, our Hall effect measurements reveal that while $T_c$ scales linearly with the buffer’s Sr-content x, the corresponding $n_s$ (measured at 10 K) remains remarkably stable across all compositions (Fig. 4a).

To estimate the effective superconducting thickness ($d_{sc}$), we investigated the dimensional characteristics of the superconductivity via the temperature dependence of the upper critical fields ($B_{c2\perp}$ and $B_{c2//}$). Figure 4b displays the $B_{c2}(T)$ curves for a representative LAO/SMO/KTO (111) sample (extended datasets are provided in Supplementary Fig. 7). By extrapolating these data to zero temperature, we determined the Ginzburg-Landau (GL) coherence lengths, $\xi_{GL}(0)$, and $d_{sc}$[43,44]. In all investigated samples, $\xi_{GL}(0)$ significantly exceeds $d_{sc}$, which, together with current-voltage characterizations (Supplementary Fig. 8), supports the 2D nature of the superconducting state across all buffered interfaces.

As summarized in Fig. 4c, $d_{sc}$ exhibits a dramatic and systematic contraction from unbuffered to manganite-buffered interfaces, particularly with increasing Sr content (x→1). A similar trend is obtained for the conducting layer thickness estimated from magnetoresistance measurements (Supplementary Fig. 9). The unbuffered LAO/KTO interface possesses a relatively diffuse superconducting channel (~4 nm for (111) and ~8 nm for (110); star symbols in Fig. 4c). For (111), $d_{sc}$ is reduced to ~2.0 nm with the LMO buffer and reaches ~1.3 nm for the SMO-buffered interface.

Consistent with enhanced interfacial confinement, the Hall mobilities of the buffered (111) and (110) interfaces are substantially lower than those of the unbuffered interfaces (Supplementary Fig. 10). Our gating experiments further show that $T_c$ can be substantially modulated while $n_s$ varies only modestly, with mobility generally decreasing as $T_c$ increases (Supplementary Fig. 11). Taken together, these results indicate that the $T_c$ enhancement is not primarily driven by an increase in $n_s$ and suggest a role for the spatial redistribution of the carriers.

A general decrease in $\xi_{GL}(0)$ also accompanies the reduction in $d_{sc}$ (Fig. 4c, Supplementary Fig. 12). However, neither mobility nor $\xi_{GL}(0)$ scales directly with $d_{sc}$ across buffered samples (Figs. 4a, 4c and Supplementary Figs. 10 and 12). In this ultrathin regime, differences in interfacial disorder and scattering among samples may also influence these transport parameters, beyond the effect of spatial confinement.

## Discussion

The transport results point to enhanced spatial confinement as a possible origin of the $T_c$ enhancement in manganite-buffered KTO interfaces. We next consider how the buffer may modify the interfacial confinement, first examining possible contributions from epitaxial strain, magnetism and ferroelectricity.

Both geometric phase analysis and $d_{111}$ lattice distortion analyses indicate no significant difference in interfacial strain within the KTO among samples with different SMO thicknesses (Supplementary Fig. 13). Furthermore, no systematic variation in interfacial strain was observed as a function of Sr content $x$ (Supplementary Fig. 14).

These results do not support epitaxial strain as the primary origin of the $T_c$ enhancement, in contrast to the strain-related enhancement reported in STO-based systems[45].

The absence of detectable Mn diffusion into the KTO channel (Fig. 1c) and reports of magnetic dead layers in ultrathin manganite films[46,47] suggest a limited role for magnetism. Furthermore, the intrinsic magnetic properties of bulk $LS_xMO$ vary non-monotonically from $x = 0$ to 1[48], whereas $T_c$ of our buffered KTO interfaces exhibits a monotonic increase (Fig. 3b). These observations do not favor a primarily magnetic origin of the $T_c$ enhancement.

Regarding ferroelectric scenarios, while SMO can exhibit ferroelectricity[49], its presence in the ~2-nm manganite buffers studied here remains unestablished. Ferroelectric polarization can modulate interfacial carrier density[50], but the nearly constant $n_s$ does not exclude changes in the local dielectric response and confining potential. Ferroelectric quantum criticality[10,25] and interfacial ferroelectricity in KTO[51,52] may also influence superconductivity. These possible contributions remain to be clarified in the present system.

The systematic dependence on buffer composition and Mn valence, together with the spectroscopic evidence of charge transfer, suggests an electrostatic origin for the enhanced confinement, as illustrated schematically in Fig. 5. In the standard LAO/KTO interface, the potential well is relatively diffuse, leading to a spatially extended superconducting channel (Fig. 5a). Upon inserting the manganite buffer, the LAO overlayer acts as a dual-path reservoir, supplying electrons to both the buffer and KTO. The buffer’s nominal Mn valence governs its charge-scavenging capacity. In this picture, the resulting charge separation establishes an extrinsic electric double layer (EDL)[53,54] above the KTO channel, with negative charge accumulation in the buffer inducing a reciprocal positive screening charge at the KTO surface (S+ within red dashed circles in Fig. 5b). These induced charges can deepen and sharpen the interfacial potential well. The local electric field may also reduce the field-dependent dielectric permittivity of KTO near the interface, further enhancing spatial confinement[51].

This physical picture is consistent with the transport trends across the buffer series. As shown in Supplementary Fig. 15, $n_s$ remains nearly constant for SMO thicknesses up to ~2.5 nm, but decreases sharply for thicker buffers, accompanied by a decrease in $T_c$. This behavior suggests that sufficiently thick buffers impede charge transfer from LAO to KTO. In the composition series, the nearly constant $n_s$ indicate that the charge supplied to the KTO channel remains relatively insensitive to x, despite changes in the buffer’s electronic state. The oxygen-deficient 15-nm thick amorphous LAO overlayer provides a substantial electron reservoir[39], allowing charge accumulation in the buffer without necessarily depleting the KTO channel. The schematic band alignment in Supplementary Fig. 16 further suggests that increasing x favors electron transfer into the manganite[27,55], providing a possible basis for stronger electrostatic confinement and the accompanying $T_c$ enhancement.

Enhanced spatial confinement could contribute to the $T_c$ enhancement through several pathways. First, the increased effective three-dimensional carrier density, $n_s/d_{sc}$, may modify the local density of states at the Fermi level. Second, closer proximity to the interface may strengthen electron-phonon coupling with KTO surface optical modes[56], a known route to $T_c$ enhancement in 2D systems[57]. Third, enhanced interfacial scattering may favor disorder-related enhancement of pairing, as discussed in fractal superconductivity scenario[58–60]. The present measurements do not distinguish the relative contributions of these processes.

The (001) interface presents a distinct case, with $d_{sc}$ ~30 nm compared with < 2 nm for the buffered (111) and (110) interfaces. It also exhibits substantially higher Hall mobility (Supplementary Fig. 10). The pronounced orientation dependence of KTO interfacial superconductivity remains incompletely understood, despite progress in characterizing its electronic structure[18,19,61] and surface phonon properties[62]. Orientation-dependent electronic structure and interfacial interactions may contribute to these differences, but the origin of the much larger $d_{sc}$ on (001) remains unresolved.

## Summary & Outlook

In conclusion, we have demonstrated that manganite buffering enhances superconductivity across all three principal KTO orientations, pushing interfacial superconductivity into the liquid-helium-4 temperature window. We achieved a record $T_c$ of 3.85 K, accompanied by an effective superconducting thickness of ~1.3 nm at the SMO-buffered (111) interface. The enhancement at nearly constant sheet carrier density across the buffer-composition series, together with the reduced effective superconducting thicknesses on (111) and (110), points to an important role for spatial confinement. Our results establish manganite buffering as an effective route to enhancing KTO interfacial superconductivity and motivate further investigation of the interplay between charge transfer, spatial confinement and superconducting pairing.

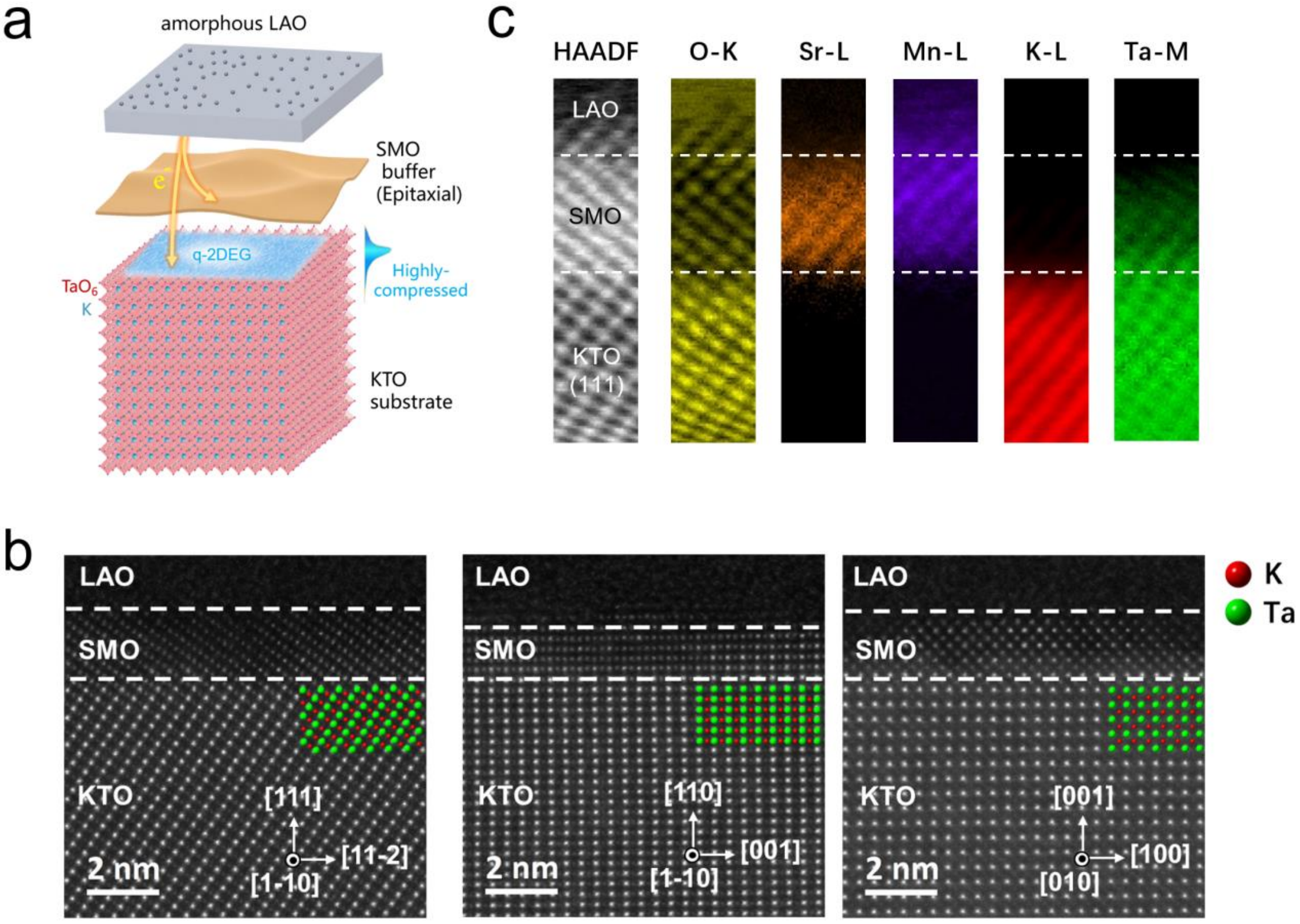

**Fig. 1 | SMO-buffered LAO/KTO heterostructure and microstructural characterization. a,** Schematic illustration of the buffered architecture comprising (from top to bottom) an amorphous LAO capping layer, a SMO buffer, and a KTO substrate. The schematic depicts the proposed dual-path charge transfer and its influence on the spatial distribution of the interfacial q-2DEG. **b,** Atomic-resolution HAADF-STEM images of the (111), (110), and (001) interfaces (left to right), demonstrating coherent epitaxial growth of the SMO buffer. White dashed lines indicate the interfaces. **c,** EELS elemental mapping of the (111) interface. The composite maps, aligned at the interface, reveal an asymmetric interfacial diffusion profile: Mn cations exhibit a subtle upward migration into LAO but no Mn diffusion into KTO is detected, while a noticeable upward diffusion of Ta into the buffer layer is observed.

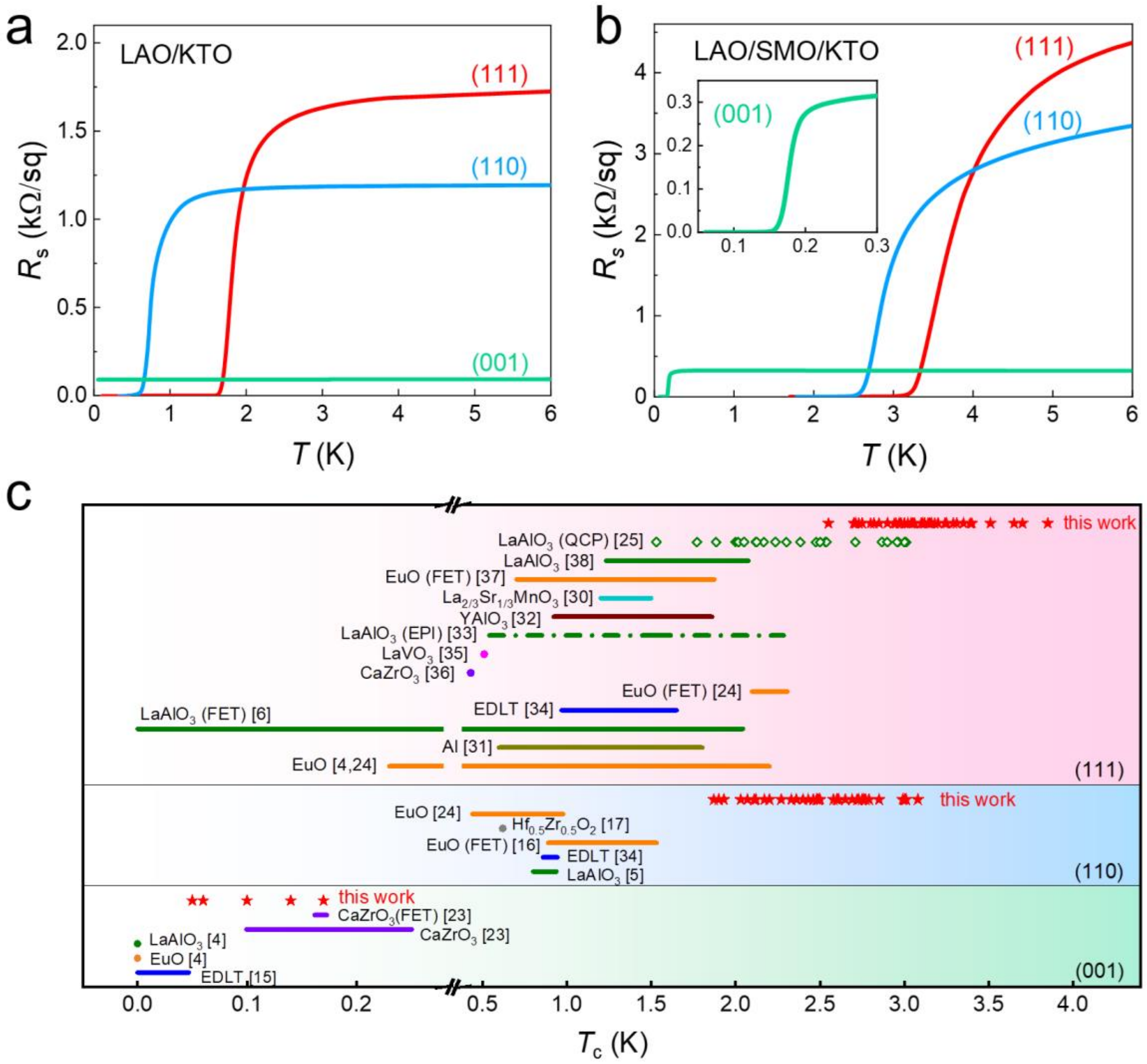

**Fig. 2 | Universal $T_c$ enhancement in manganite-buffered LAO/KTO heterostructures. a, b,** Temperature-dependent sheet resistance $R_s(T)$ of **(a)** unbuffered and **(b)** 2-nm-SMO-buffered LAO/KTO interfaces with (111), (110), and (001) orientations. Inset in **(b)** highlights the emergent superconductivity at the previously inactive (001) interface. **c,** Compilation of reported $T_c$ values for KTO-based systems engineered with various capping layers, epitaxial growth (EPI), field-effect transistor (FET)/electric double-layer transistor (EDLT) gating, and quantum critical point (QCP) approaches. Our SMO-buffered results (red stars) show the highest reported midpoint $T_c$ values for the (111) and (110) orientations, reaching 3.85 K and 3.0 K, respectively.

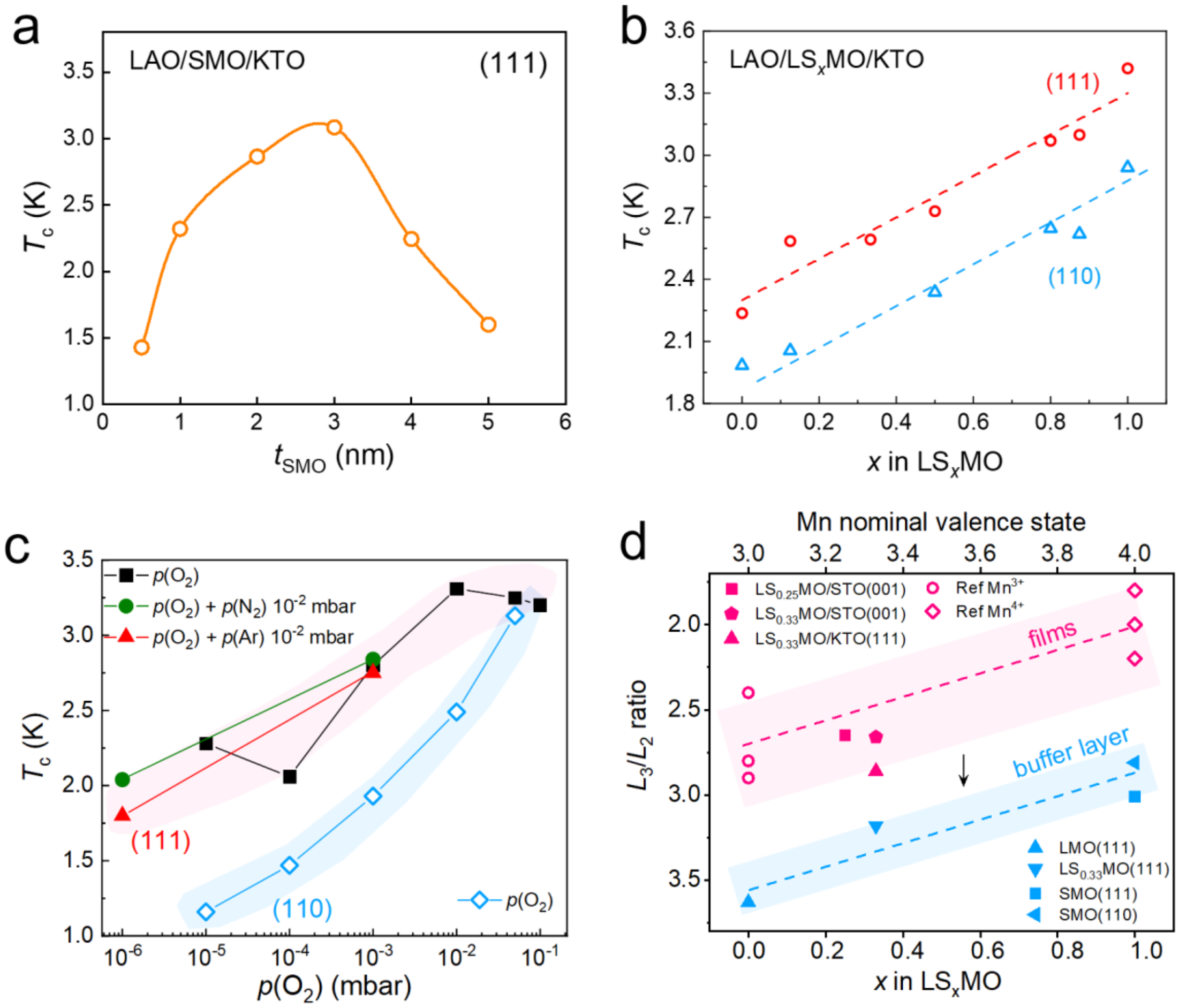

**Fig. 3 | $T_c$ modulation via buffer thickness and Mn-valence engineering.** **a,** Dependence of $T_c$ on SMO buffer thickness for the (111) orientation. **b,** $T_c$ as a function of Sr content x in 2-nm-LS$_x$MO-buffered heterostructures for both (111) and (110) orientations. **c,** $T_c$ as a function of oxygen partial pressure $p(O_2)$ during SMO deposition. Circle and triangle symbols denote control experiments with an additional $10^{-2}$ mbar $N_2$ or Ar at the corresponding $p(O_2)$. **d,** Spectroscopic evidence of Mn-valence shift in LS$_x$MO buffer layers. Comparison of Mn $L_3/L_2$ white-line ratios from EELS between the LS$_x$MO buffer layers (blue shading) and the corresponding LS$_x$MO control films (solid points in pink). Open circles indicate literature values for $Mn^{3+}$ ($LaMnO_3$ and $SrMnO_{2.5}$)[40–42] and $Mn^{4+}$ ($SrMnO_3$ and $CaMnO_3$)[40–42]. Dashed lines serve as guides to the eye. Arrows highlight the increased $L_3/L_2$ ratio within the buffer layers relative to their film counterparts, indicating a reduction in Mn valence and supporting electron transfer from the amorphous LAO overlayer into the buffer.

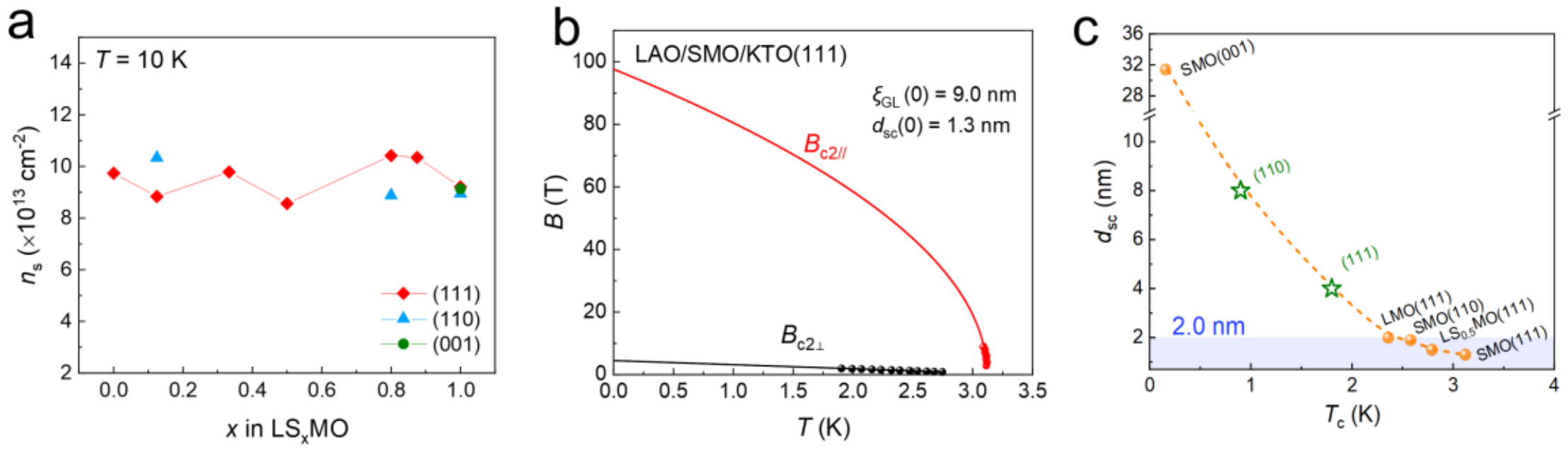

**Fig. 4 | Dimensional confinement and decoupling of $T_c$ from carrier density. a,** $n_s$ (measured at 10 K) as a function of Sr content x for the $LS_xMO$-buffered series. **b,** Temperature dependence of the out-of-plane and in-plane upper critical fields for a representative LAO/SMO/KTO (111) heterostructure. **c,** Evolution of the effective superconducting thickness $d_{sc}$ estimated using the 2D Ginzburg-Landau model. Open stars denote unbuffered LAO/KTO. The light-blue shaded region highlights the regime of enhanced interfacial confinement.

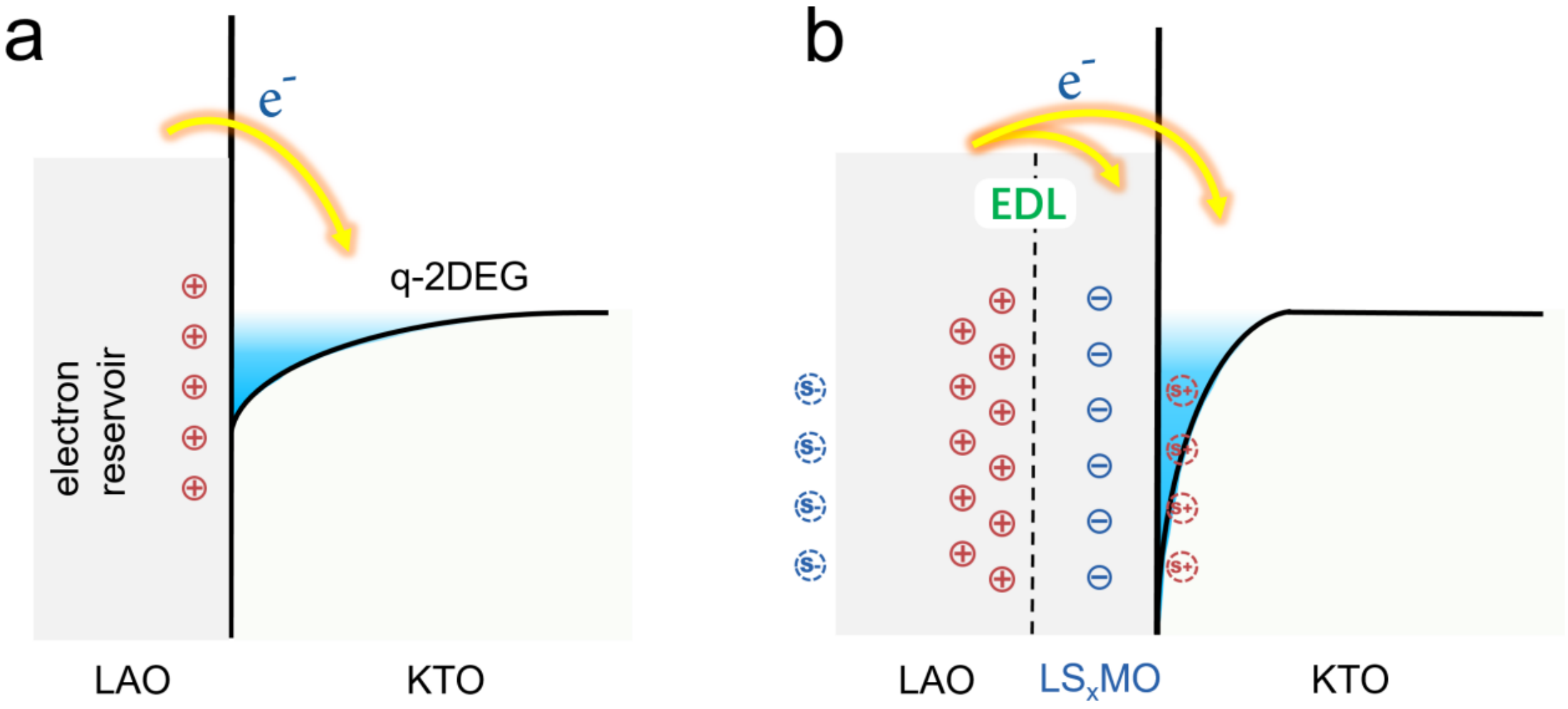

**Fig. 5 | Schematic electrostatic model of buffer-induced interfacial confinement. a, b,** Schematic interfacial potential wells in KTO and charge-transfer processes for (**a**) unbuffered LAO/KTO and (**b**) $LS_xMO$-buffered heterostructures. In (**a**), the LAO overlayer serves as an electron reservoir, populating the KTO surface to form a q-2DEG within a relatively diffuse potential well. In (**b**), the manganite buffer layer acts as an epitaxial charge sink, partitioning the electron transfer from the LAO into both the buffer and the KTO. In this model, the resulting charge separation establishes an extrinsic electric double layer (EDL) above the KTO channel. Negative charge accumulation in the buffer induces a reciprocal positive screening charge at the KTO surface, which deepens and sharpens the interfacial potential well, enhancing spatial confinement in KTO.

# References

[1] A. Ohtomo, and H.Y. Hwang, “A high-mobility electron gas at the $LaAlO_3/SrTiO_3$ heterointerface,” Nature **427**(6973), 423–426 (2004).

[2] N. Reyren, S. Thiel, A.D. Caviglia, L.F. Kourkoutis, G. Hammerl, C. Richter, C.W. Schneider, T. Kopp, A.S. Ruetschi, D. Jaccard, M. Gabay, D.A. Muller, J.M. Triscone, and J. Mannhart, “Superconducting interfaces between insulating oxides,” Science **317**(5842), 1196–1199 (2007).

[3] A.D. Caviglia, S. Gariglio, N. Reyren, D. Jaccard, T. Schneider, M. Gabay, S. Thiel, G. Hammerl, J. Mannhart, and J.M. Triscone, “Electric field control of the $LaAlO_3/SrTiO_3$ interface ground state,” Nature **456**(7222), 624–627 (2008).

[4] C. Liu, X. Yan, D. Jin, Y. Ma, H.-W. Hsiao, Y. Lin, T.M. Bretz-Sullivan, X. Zhou, J. Pearson, B. Fisher, J.S. Jiang, W. Han, J.-M. Zuo, J. Wen, D.D. Fong, J. Sun, H. Zhou, and A. Bhattacharya, “Two-dimensional superconductivity and anisotropic transport at $KTaO_3$ (111) interfaces,” Science **371**(6530), 716–721 (2021).

[5] Z. Chen, Z. Liu, Y. Sun, X. Chen, Y. Liu, H. Zhang, H. Li, M. Zhang, S. Hong, T. Ren, C. Zhang, H. Tian, Y. Zhou, J. Sun, and Y. Xie, “Two-dimensional superconductivity at the $LaAlO_3/KTaO_3$ (110) heterointerface,” Phys. Rev. Lett. **126**(2), 026802 (2021).

[6] Z. Chen, Y. Liu, H. Zhang, Z. Liu, H. Tian, Y. Sun, M. Zhang, Y. Zhou, J. Sun, and Y. Xie, “Electric field control of superconductivity at the $LaAlO_3/KTaO_3$ (111) interface,” Science **372**(6543), 721–724 (2021).

[7] X. Hua, “Superconducting stripes induced by ferromagnetic proximity in an oxide heterostructure,” Nat. Phys. **20**, 957–963 (2024).

[8] H.Y. Hwang, Y. Iwasa, M. Kawasaki, B. Keimer, N. Nagaosa, and Y. Tokura, “Emergent phenomena at oxide interfaces,” Nat. Mater. **11**(2), 103–113 (2012).

[9] G. Scheerer, M. Boselli, D. Pulmannova, C.W. Rischau, A. Waelchli, S. Gariglio, E. Giannini, D. Van Der Marel, and J.-M. Triscone, “Ferroelectricity, superconductivity, and $SrTiO_3$—passions of K.A. Müller,” Condens. Matter **5**(4), 60 (2020).

[10] J.M. Edge, Y. Kedem, U. Aschauer, N.A. Spaldin, and A.V. Balatsky, “Quantum critical origin of the superconducting dome in $SrTiO_3$,” Phys. Rev. Lett. **115**(24), 247002 (2015).

[11] C.W. Rischau, X. Lin, C.P. Grams, D. Finck, S. Harms, J. Engelmayer, T. Lorenz, Y. Gallais, B. Fauqué, J. Hemberger, and K. Behnia, “A ferroelectric quantum phase transition inside the superconducting dome of $Sr_{1-x}Ca_xTiO_{3-\delta}$,” Nat. Phys. **13**(7), 643–648 (2017).

[12] Y. Tomioka, N. Shirakawa, and I.H. Inoue, “Superconductivity enhancement in polar metal regions of $Sr_{0.95}Ba_{0.05}TiO_3$ and $Sr_{0.985}Ca_{0.015}TiO_3$ revealed by systematic Nb doping,” Npj Quantum Mater. **7**(1), 1–8 (2022).

[13] K. Ahadi, L. Galletti, Y. Li, S. Salmani-Rezaie, W. Wu, and S. Stemmer, “Enhancing superconductivity in $SrTiO_3$ films with strain,” Sci. Adv. **5**, eaaw0120 (2019).

[14] R. Russell, N. Ratcliff, K. Ahadi, L. Dong, S. Stemmer, and J.W. Harter, “Ferroelectric enhancement of superconductivity in compressively strained $SrTiO_3$ films,” Phys. Rev. Mater. **3**(9), 091401 (2019).

[15] K. Ueno, S. Nakamura, H. Shimotani, H.T. Yuan, N. Kimura, T. Nojima, H. Aoki, Y. Iwasa, and M. Kawasaki, “Discovery of superconductivity in $KTaO_3$ by electrostatic carrier doping,” Nat. Nanotechnol. **6**(7), 408–12 (2011).

[16] X. Hua, F. Meng, Z. Huang, Z. Li, S. Wang, B. Ge, Z. Xiang, and X. Chen, “Tunable two-

dimensional superconductivity and spin-orbit coupling at the $EuO/KTaO_3(110)$ interface,” Npj Quantum Mater. **7**(1), 97 (2022).

[17] Y. Gan, F. Yang, L. Kong, X. Chen, H. Xu, J. Zhao, G. Li, Y. Zhao, L. Yan, Z. Zhong, Y. Chen, and H. Ding, “Light-induced giant Rashba spin–orbit coupling at superconducting $KTaO_3(110)$ heterointerfaces,” Adv. Mater. **35**(25), 2300582 (2023).

[18] H. Xu, H. Li, N. Gauquelin, X. Chen, W.-F. Wu, Y. Zhao, L. Si, D. Tian, L. Li, Y. Gan, S. Qi, M. Li, F. Hu, J. Sun, D. Jannis, P. Yu, G. Chen, Z. Zhong, M. Radovic, J. Verbeeck, Y. Chen, and B. Shen, “Giant tunability of Rashba splitting at cation-exchanged polar oxide interfaces by selective orbital hybridization,” Adv. Mater. **36**(29), 2313297 (2024).

[19] L.M. Vicente-Arche, J. Bréhin, S. Varotto, M. Cosset-Cheneau, S. Mallik, R. Salazar, P. Noël, D.C. Vaz, F. Trier, S. Bhattacharya, A. Sander, P. Le Fèvre, F. Bertran, G. Saiz, G. Ménard, N. Bergeal, A. Barthélémy, H. Li, C.-C. Lin, D.E. Nikonov, I.A. Young, J.E. Rault, L. Vila, J.-P. Attané, and M. Bibes, “Spin–charge interconversion in $KTaO_3$ 2D electron gases,” Adv. Mater. **33**(43), 2102102 (2021).

[20] F. Trier, P. Noël, J.-V. Kim, J.-P. Attané, L. Vila, and M. Bibes, “Oxide spin-orbitronics: Spin–charge interconversion and topological spin textures,” Nat. Rev. Mater. **7**(4), 258–274 (2022).

[21] A. Gupta, H. Silotia, A. Kumari, M. Dumen, S. Goyal, R. Tomar, N. Wadehra, P. Ayyub, and S. Chakraverty, “$KTaO_3$ —The New Kid on the Spintronics Block,” Adv. Mater. **34**(9), 2106481 (2022).

[22] J. Levy, “Correlated nanoelectronics and the second quantum revolution,” APL Mater. **10**(11), 110901 (2022).

[23] L. Chen, S. Zhou, D. Tian, Y. Xiao, Q. Gao, Y. Wang, Y. Chen, F. Hu, B. Shen, J. Sun, W. Zhao, J. Zhang, and H. Zhang, “Two-dimensional superconductivity at the $CaZrO_3/KTaO_3$ (001) heterointerfaces,” 10.48550/arXiv.2507.01392 (2025).

[24] C. Liu, X. Zhou, D. Hong, B. Fisher, H. Zheng, J. Pearson, J.S. Jiang, D. Jin, M.R. Norman, and A. Bhattacharya, “Tunable superconductivity and its origin at $KTaO_3$ interfaces,” Nat. Commun. **14**(1), 951 (2023).

[25] J. Kim, M. Yu, A. Omran, J. Yang, R. Ramachandran, W.O. Nachlas, P. Irvin, J. Levy, and C.-B. Eom, “Enhanced superconductivity at quantum-critical $KTaO_3$ interfaces,” 10.48550/arXiv.2511.12904 (2025).

[26] R. Dingle, H.L. Störmer, A.C. Gossard, and W. Wiegmann, “Electron mobilities in modulation-doped semiconductor heterojunction superlattices,” Appl. Phys. Lett. **33**(7), 665–667 (1978).

[27] Y.Z. Chen, F. Trier, T. Wijnands, R.J. Green, N. Gauquelin, R. Egoavil, D.V. Christensen, G. Koster, M. Huijben, N. Bovet, S. Macke, F. He, R. Sutarto, N.H. Andersen, J.A. Sulpizio, M. Honig, G.E. Prawiroatmodjo, T.S. Jespersen, S. Linderoth, S. Ilani, J. Verbeeck, G. Van Tendeloo, G. Rijnders, G.A. Sawatzky, and N. Pryds, “Extreme mobility enhancement of two-dimensional electron gases at oxide interfaces by charge-transfer-induced modulation doping,” Nat. Mater. **14**(8), 801–6 (2015).

[28] M. Trama, R. Citro, and C.A. Perroni, “Inhomogeneous superconductivity in (001), (110) and (111) $KTaO_3$ two-dimensional electronic gas: Tc driven from electronic confinement,” 10.48550/arXiv.2602.22316 (2026).

[29] H. Zhang, H. Zhang, X. Yan, X. Zhang, Q. Zhang, J. Zhang, F. Han, L. Gu, B. Liu, Y. Chen, B. Shen, and J. Sun, “Highly Mobile Two-Dimensional Electron Gases with a Strong Gating Effect at the Amorphous $LaAlO_3/KTaO_3$ Interface,” ACS Appl. Mater. Interfaces **9**(41), 36456–36461 (2017).

[30] E.G. Arnault, A.H. Al-Tawhid, S. Salmani-Rezaie, D.A. Muller, D.P. Kumah, M.S. Bahramy, G. Finkelstein, and K. Ahadi, “Anisotropic superconductivity at $KTaO_3$(111) interfaces,” Sci. Adv. **9**, eadf1414 (2023).

[31] S. Mallik, G.C. Ménard, G. Saïz, H. Witt, J. Lesueur, A. Gloter, L. Benfatto, M. Bibes, and N. Bergeal, “Superfluid stiffness of a $KTaO_3$-based two-dimensional electron gas,” Nat. Commun. **13**(1), 4625 (2022).

[32] G. Zhang, L. Wang, J. Wang, G. Li, G. Huang, G. Yang, H. Xue, Z. Ning, Y. Wu, J.-P. Xu, Y. Song, Z. An, C. Zheng, J. Shen, J. Li, Y. Chen, and W. Li, “Spontaneous rotational symmetry breaking in $KTaO_3$ heterointerface superconductors,” Nat. Commun. **14**(1), 3046 (2023).

[33] J. Kim, M. Yu, J.-W. Lee, S.-L. Shang, G.-Y. Kim, P. Pal, J. Seo, N. Campbell, K. Eom, R. Ramachandran, M.S. Rzchowski, S.H. Oh, S.-Y. Choi, Z.-K. Liu, J. Levy, and C.-B. Eom, “Electronic-grade epitaxial (111) $KTaO_3$ heterostructures,” Sci. Adv. **10**(21), eadk4288 (2024).

[34] T. Ren, M. Li, X. Sun, L. Ju, Y. Liu, S. Hong, Y. Sun, Q. Tao, Y. Zhou, Z. Xu, and Y. Xie, “Two-dimensional superconductivity at the surfaces of $KTaO_3$ gated with ionic liquid,” Sci. Adv. **8**, eabn4273 (2022).

[35] Y. Liu, Z. Liu, M. Zhang, Y. Sun, H. Tian, and Y. Xie, “Superconductivity in epitaxially grown $LaVO_3/KTaO_3$(111) heterostructures,” Chin. Phys. B **32**(3), 037305 (2023).

[36] X. Zhang, T. Zhu, S. Zhang, Z. Chen, A. Song, C. Zhang, R. Gao, W. Niu, Y. Chen, F. Fei, Y. Tai, G. Li, B. Ge, W. Lou, J. Shen, H. Zhang, K. Chang, F. Song, R. Zhang, and X. Wang, “Light-induced giant enhancement of nonreciprocal transport at $KTaO_3$-based interfaces,” Nat. Commun. **15**(1), 2992 (2024).

[37] W. Qiao, Y. Ma, J. Yan, W. Xing, Y. Yao, R. Cai, B. Li, R. Xiong, X.C. Xie, X. Lin, and W. Han, “Gate tunability of the superconducting state at the $EuO/KTaO_3$ (111) interface,” Phys. Rev. B **104**(18), 184505 (2021).

[38] L. Cheng, J. Liu, T. Liu, P. Chen, M. Zhang, J. Li, F. Ye, Q. Wang, W. Liu, J. Kang, and J. Zhang, “Interplay of spin-orbit coupling and trigonal crystal field enhances superconductivity in $LaAlO_3/KTaO_3$ (111),” 10.48550/arXiv.2511.15526 (2025).

[39] Y. Sun, Y. Liu, S. Hong, Z. Chen, M. Zhang, and Y. Xie, “Critical thickness in superconducting $LaAlO_3/KTaO_3$ (111) heterostructures,” Phys. Rev. Lett. **127**(8), 086804 (2021).

[40] S. Kobayashi, Y. Tokuda, T. Mizoguchi, N. Shibata, Y. Sato, Y. Ikuhara, and T. Yamamoto, “Quantitative analyses of oxidation states for cubic $SrMnO_3$ and orthorhombic $SrMnO_{2.5}$ with electron energy loss spectroscopy,” J. Appl. Phys. **108**(12), 124903 (2010).

[41] R. Cortés-Gil, A. Hernando, J. M. Alonso, K. M. Sigcho-Villacís, A. Azor-Lafarga, J. L. Martínez, M. Luisa Ruiz-González, and J. M. González-Calbet, “Novel insights into the magnetic behavior of non-stoichiometric $LaMnO_{3+\delta}$ nanoparticles,” J. Mater. Chem. C **9**(32), 10361–10371 (2021).

[42] M. Varela, M.P. Oxley, W. Luo, J. Tao, M. Watanabe, A.R. Lupini, S.T. Pantelides, and S.J. Pennycook, “Atomic-resolution imaging of oxidation states in manganites,” Phys. Rev. B **79**(8), 085117 (2009).

[43] Y. Kozuka, M. Kim, C. Bell, B.G. Kim, Y. Hikita, and H.Y. Hwang, “Two-dimensional normal-state quantum oscillations in a superconducting heterostructure,” Nature **462**(7272), 487–490 (2009).

[44] Y. Saito, Y. Kasahara, J. Ye, Y. Iwasa, and T. Nojima, “Metallic ground state in an ion-gated two-dimensional superconductor,” Science **350**(6259), 409–413 (2015).

[45] I. Silber, A. Azulay, A. Basha, D. Ketchker, M. Baskin, A. Yagoda, L. Kornblum, A. Kohn, and Y.

Dagan, “Enhanced superconductivity in $SrTiO_3$-based interfaces via amorphous $Al_2O_3$ capping,” Phys. Rev. Mater. **8**(8), 084803 (2024).

[46] R.P. Borges, W. Guichard, J.G. Lunney, J.M.D. Coey, and F. Ott, “Magnetic and electric ‘dead’ layers in $(La_{0.7}Sr_{0.3})MnO_3$ thin films,” J. Appl. Phys. **89**(7), 3868–3873 (2001).

[47] J.Z. Sun, D.W. Abraham, R.A. Rao, and C.B. Eom, “Thickness-dependent magnetotransport in ultrathin manganite films,” Appl. Phys. Lett. **74**(20), 3017–3019 (1999).

[48] H. Fujishiro, T. Fukase, and M. Ikebe, “Charge ordering and sound velocity anomaly in $La_{1-X}Sr_XMnO_3$ ($X \geq 0.5$),” J. Phys. Soc. Jpn. **67**(8), 2582–2585 (1998).

[49] “Review on recent developments in the ferroelectric material $SrMnO_3$,” Hybrid Adv. **10**, 100456 (2025).

[50] T. Vu Thanh, J.-W. Chen, P.-C. Huang, B.-C. Huang, Y. Cao, C.-H. Yeh, H.-J. Liu, E.A. Eliseev, A.N. Morozovska, J.-Y. Lin, Y.-C. Chen, M.-W. Chu, P.-W. Chiu, Y.-P. Chiu, L.-Q. Chen, C.-L. Wu, and Y.-H. Chu, “Ferroelectric Control of the Conduction at the $LaAlO_3/SrTiO_3$ Heterointerface,” Adv. Mater. **25**(24), 3357–3364 (2013).

[51] M. Zhang, M. Qin, Y. Sun, S. Hong, Y. Zhou, and Y. Xie, “Enhanced superconductivity and coexisting ferroelectricity at oxide interfaces,” Nat. Commun. **17**, 219 (2026).

[52] M.D. Dong, X.B. Cheng, M. Zhang, and J. Wu, “Strongly coupled interface ferroelectricity and interface superconductivity in amorphous $LaAlO_3/KTaO_3(111)$,” Nat. Commun. **17**, 2805 (2026).

[53] D.C. Grahame, “The electrical double layer and the theory of electrocapillarity.,” Chem. Rev. **41**(3), 441–501 (1947).

[54] J. Wu, “Understanding the electric double-layer structure, capacitance, and charging dynamics,” Chem. Rev. **122**(12), 10821–10859 (2022).

[55] Y.Z. Chen, Y.L. Gan, D.V. Christensen, Y. Zhang, and N. Pryds, “Effect of Sr-doping of $LaMnO_3$ spacer on modulation-doped two-dimensional electron gases at oxide interfaces,” J. Appl. Phys. **121**(9), 095305 (2017).

[56] X. Chen, T. Yu, Y. Liu, Y. Sun, M. Lei, N. Guo, Y. Fan, X. Sun, M. Zhang, F. Alarab, V.N. Strocov, Y. Wang, T. Zhou, X. Liu, F. Lu, W. Liu, Y. Xie, R. Peng, H. Xu, and D. Feng, “Orientation-dependent electronic structure in interfacial superconductors $LaAlO_3/KTaO_3$,” Nat. Commun. **15**(1), 7704 (2024).

[57] J.J. Lee, F.T. Schmitt, R.G. Moore, S. Johnston, Y.-T. Cui, W. Li, M. Yi, Z.K. Liu, M. Hashimoto, Y. Zhang, D.H. Lu, T.P. Devereaux, D.-H. Lee, and Z.-X. Shen, “Interfacial mode coupling as the origin of the enhancement of Tc in FeSe films on $SrTiO_3$,” Nature **515**(7526), 245–248 (2014).

[58] K. Zhao, H. Lin, X. Xiao, W. Huang, W. Yao, M. Yan, Y. Xing, Q. Zhang, Z.-X. Li, S. Hoshino, J. Wang, S. Zhou, L. Gu, M.S. Bahramy, H. Yao, N. Nagaosa, Q.-K. Xue, K.T. Law, X. Chen, and S.-H. Ji, “Disorder-induced multifractal superconductivity in monolayer niobium dichalcogenides,” Nat. Phys. **15**(9), 904–910 (2019).

[59] M.V. Feigel’man, L.B. Ioffe, V.E. Kravtsov, and E. Cuevas, “Fractal superconductivity near localization threshold,” Ann. Phys. **325**(7), 1390–1478 (2010).

[60] B. Sacépé, M. Feigel’man, and T.M. Klapwijk, “Quantum breakdown of superconductivity in low-dimensional materials,” Nat. Phys. **16**(7), 734–746 (2020).

[61] S. Mallik, B. Göbel, H. Witt, L.M. Vicente-Arche, S. Varotto, J. Bréhin, G. Ménard, G. Saïz, D. Tamsaout, A.F. Santander-Syro, F. Fortuna, F. Bertran, P. Le Fèvre, J. Rault, I. Boventer, I. Mertig, A. Barthélémy, N. Bergeal, A. Johansson, and M. Bibes, “Electronic band structure of superconducting $KTaO_3$ (111) interfaces,” APL Mater. **11**(12), 121108 (2023).

[62] T. Liu, J. Li, S. Zhang, T. Zhou, F. Lu, X. Chen, J. Liu, L. Cheng, X. Liu, W. Li, Y. Xie, X. Zhai, R. Peng, and W.-T. Liu, “Orientational enhancement of surface phonon polarity in superconducting $KTaO_3$ interfaces,” Nat. Commun., (2026).